\documentclass[preprint,nopreprintline,authoryear,12pt]{elsarticle}
\usepackage[T1]{fontenc}
\usepackage[utf8]{inputenc}
\usepackage{lmodern}
\usepackage{amsmath,amssymb}
\usepackage{graphicx}
\setkeys{Gin}{keepaspectratio}
\usepackage{longtable,booktabs,array,calc}
\usepackage[labelformat=empty,labelsep=none]{caption}
\usepackage[hidelinks]{hyperref}
\DeclareUnicodeCharacter{03B2}{\ensuremath{\beta}}
\newenvironment{statement}{\par\addvspace{\medskipamount}\itshape\everypar{{\setbox0\lastbox}\everypar{}}}{\par\addvspace{\medskipamount}}
\journal{Journal of Monetary Economics}
\usepackage[margin=1.25in]{geometry}
\begin{document}
\begin{frontmatter}
\title{When Do Open-Loop Nash Equilibria of Policy Games Exist? A Counting Identity}
\author{Mitsuhiro Okano\corref{cor1}}
\ead{okano@ogu.ac.jp}
\cortext[cor1]{Corresponding author.}
\address{Faculty of Economics, Osaka Gakuin University, 2-36-1 Kishibeminami, Suita-City, Osaka 564-8511, Japan}
\begin{abstract}
Open-loop Nash policy games often lack a unique equilibrium for the instruments researchers want to use. Interest-rate strategies fail because an interest-rate peg is indeterminate; against a fiscal authority, unless cross effects are strong, they work only if debt would grow faster than the inverse of the policymakers' discount factor with instruments held fixed. In a two-country New Keynesian model with complete markets, inflation strategies can fail under strong expenditure switching, with a closed-form boundary under sticky prices. Indeterminacy is ruled out in a class of economies requiring, for example, that firms discount at the policymakers' rate and no lagged state with its own dynamics, such as government debt, enter the private sector. The results rest on an exact counting identity for linear-quadratic rational-expectations games, which splits the gap between stable and required roots into the policymakers' best responses, the private sector with instruments pegged, and the instruments' cross effects.
\end{abstract}
\begin{keyword}
Policy games \sep Open-loop Nash equilibrium \sep Equilibrium existence \sep Indeterminacy \sep International policy coordination
\JEL C62 \sep C73 \sep E52 \sep E61 \sep E63 \sep F42
\end{keyword}
\end{frontmatter}

\hypertarget{sec-intro}{%
\section*{1. Introduction}\label{sec-intro}}
\addcontentsline{toc}{section}{1. Introduction}

Which instruments can policymakers use when they play a game against each other? Open-loop Nash games are the standard tool for measuring the gains from policy cooperation: between two central banks, between a central bank and a fiscal authority, or between a central bank and a macroprudential regulator. The comparison presupposes that the non-cooperative game has a unique equilibrium, and for many choices of instruments it does not. \citet[p.~74]{BodensteinGuerrieriLaBriola2019} report that ``any combination of instruments involving the nominal interest rate leads to equilibrium indeterminacy in the open-loop Nash game'', in a two-country model and again in a model with banks. \citet{Coenen2008} find that interest-rate strategies, in which each central bank chooses the path of its interest rate, do not deliver saddle-path stable equilibria (the equilibrium is ``locally explosive'', their footnote 10). With producer-price inflation strategies the Nash equilibrium of their benchmark calibration is indeterminate, while with consumer-price inflation strategies it is saddle-path stable. In a two-country model with deep consumption habits and sticky prices, \citet[Section 5.4.1]{Okano2025} obtains a stable open-loop Nash equilibrium only for weak habits. In each case the failure is found numerically, and the reason is left open or only conjectured.

This paper explains why the first choice of instrument, the nominal interest rate, fails, and gives conditions under which the alternative, inflation, fails too. It has three results.

First, \emph{interest-rate strategies fail because an interest-rate peg is indeterminate.} Suppose that pegging the instruments leaves the private sector with one stable root too many, as an interest-rate peg does \citep{SargentWallace1975}. Each policymaker's shadow values obey the mirror image of the same system and bring one stable root too few. With two policymakers and weak cross effects the sum is \(1 - 1 - 1 = -1\): indeterminacy under the peg becomes non-existence in the game. With a single policymaker the two cancel, which is why the peg causes no such failure under cooperation. In both models of \citet{BodensteinGuerrieriLaBriola2019}, at their calibrations, the games that involve an interest-rate instrument have no equilibrium, rather than many (Section 4). Interest-rate strategies work only if something else in the game supplies the missing explosive root. In a game between a central bank and a fiscal authority, debt can do so. When cross effects (the effects of each policymaker's instrument on the other's marginal objective) are not too strong, it does exactly when debt would grow faster than \(1/\beta\) with the instruments held fixed, where \(\beta\) is the policymakers' discount factor (Proposition 4). This condition is stricter than active fiscal policy in the sense of \citet{Leeper1991}: it requires the primary surplus to fall automatically as debt rises, so if the surplus instead rises with debt, interest-rate strategies have no equilibrium in this game. If the central bank sets inflation instead, the roles reverse: with cross effects again not too strong, the same condition on debt makes the game indeterminate.

Second, \emph{in open economies, inflation strategies can fail when expenditure switching is strong.} In a symmetric two-country New Keynesian model with complete markets, consumer-price inflation strategies have no equilibrium in the sticky-price limit once the trade elasticity exceeds a threshold that depends only on openness, the intertemporal elasticity and the elasticity of labor supply. The threshold equals one without home bias and exceeds one with it; with openness \(0.4\), an inverse intertemporal elasticity of \(2\) and a unit elasticity of labor supply it is about \(1.2\) (Section 6 gives it in closed form). The boundary is that of the period-two test described below; that the test decides existence in this model is verified numerically on our baseline grid, which has a unit elasticity of labor supply. With a unit elasticity of labor supply, producer-price strategies in the same limit fail only at trade elasticities roughly two to four times this threshold, the opposite of the ranking that \citet{Coenen2008} find in a larger model (Section 6 compares the two models). Failures under either inflation instrument are less common when prices are more flexible or labor supply is less elastic, and on our baseline grid they disappear at the lower elasticities of labor supply we tried (one half and below). With incomplete international markets the failures move: those at high trade elasticities do not occur on our grid, and failures appear instead at low ones.

Third, \emph{in a class of economies that we call \(\beta\)-self-adjoint, failures take the form of non-existence, never indeterminacy} (Theorem 2). In these economies the roots of the Nash system come in pairs \(\lambda\) and \(1/(\beta\bar\lambda)\), as in a single-agent discounted problem, so stable roots can be missing but never in excess. The class (Definition 1, Remark 1) excludes, among other things, firms that discount the future at a rate other than the policymakers' and lagged states with their own dynamics, such as government debt; relative prices, which accumulate inflation rates, are allowed. Games in interest rates are outside it too (Section 5). The first two exclusions matter in our applications: firms that discount more than policymakers, as under cognitive discounting, make indeterminacy possible in an open economy, and debt that would grow faster than \(1/\beta\) with the instruments held fixed can make the monetary--fiscal game with inflation instruments indeterminate. Habits in consumption also introduce a lagged state with its own dynamics, so the models of \citet{Coenen2008} and \citet{Okano2025} lie outside the class. The theorem therefore does not exclude indeterminacy there, and whether the equilibrium is unique, indeterminate or absent can depend on the instrument, as in the former, and on the strength of habits, as in the latter.\footnote{We do not identify what produces the indeterminacy under producer-price strategies in \citet{Coenen2008} or the failure with deep habits in \citet{Okano2025}.}

All three results rest on one tool. Whether a Nash equilibrium exists and is unique is a Blanchard--Kahn question. Let \(D\) be the gap between the number of stable roots of the Nash system and the number required: \(D = 0\) means a unique equilibrium, \(D < 0\) none (in the Blanchard--Kahn sense of Section 2), and \(D > 0\) indeterminacy (under the usual rank condition, Section 2). Answering the question directly requires deriving every policymaker's first-order conditions and solving the game, and a failure then comes without a reason. Under standard regularity conditions, for any number \(N\) of policymakers with quadratic objectives, our counting identity (Theorem 1) instead expresses \(D\) through the counts of simpler problems (Corollary 1):
\[
D = \sum_k D_k^{BR} + (N-1)(D_J + a_J) + W_\times ,
\]
where \(D_k^{BR}\) is the gap of policymaker \(k\)'s best-response problem (\(BR\)), its own problem when the others' instruments are held fixed; \(D_J + a_J\) is the Blanchard--Kahn count of the private sector alone when all instruments are held fixed (the \emph{joint peg}), counted as explosive roots in excess of the number required, with \(a_J\) a correction, defined in Section 2, for roots of modulus between \(1\) and \(1/\beta\) that is zero without discounting; and \(W_\times\), the winding number of the cross effects, counts zeros minus poles, inside the unit circle, of the determinant of own and cross effects relative to that of own effects alone.

Each part can be computed before solving the game, and each has an economic reading. When best responses are well posed, a nonzero \(D_J + a_J\) is a type (i), or joint-peg, failure: a private sector with too few explosive roots, such as the Sargent--Wallace indeterminacy of an interest-rate peg, makes it negative, and the game then has too few stable roots. This term depends on the private sector alone. For example, the failures that \citet{BodensteinGuerrieriLaBriola2019} report for every combination involving the nominal interest rate can be traced to the peg before any first-order condition is derived. A nonzero \(W_\times\) is a type (ii), or cross-effect, failure. It requires a frequency at which the cross effects outweigh the own effects (Proposition 1): along some path of the instruments, such as a persistent or an alternating one, a policymaker's marginal objective must respond more to the others' instruments than to its own.

In the economies covered by Theorem 2, the \emph{period-two test} checks the sign of the determinant of the matrix of own and cross effects at two extremes: for instrument paths that persist and for paths that alternate in sign every period; when that determinant changes sign at most once in between, the test decides whether type (ii) occurs (Proposition 3). The trade-elasticity boundary above is this test in closed form. In practice, the joint peg and the period-two test tell a modeler which combinations of instruments admit a well-defined Nash benchmark before any comparison of welfare under cooperation and non-cooperation is made. The choice of instrument is therefore part of the specification of the game, not a computational device: switching instruments until the solver succeeds changes the game whose outcome is compared with cooperation.

\emph{Related literature.} Non-cooperative policy games are the benchmark for measuring the gains from cooperation between central banks \citep{ClaridaGaliGertler2002, Pappa2004, BenignoBenigno2006, CorsettiDedolaLeduc2010}, between monetary and fiscal authorities \citep{DixitLambertini2003, AdamBilli2008}, and between monetary and macroprudential authorities \citep{DePaoliPaustian2017, VanderGhote2021, Carrillo2021}. The recent surge in global inflation has revived the question for central banks \citep{Caldara2024, GuerrieriLorenzoniWerning2025, FornaroRomei2026}. These papers differ in the timing and information of the game; our results concern the open-loop Nash game, the form computed by \citet{Coenen2008} and \citet{BodensteinGuerrieriLaBriola2019}. \citet[p.~241]{CurrieLevine1985} already noted that ``a Nash equilibrium may not exist and if it does it may not be unique'', and judged analytical conditions for existence in rational-expectations policy games ``a formidable task''. Early dynamic policy games with forward-looking private sectors were solved numerically \citep{MillerSalmon1985}. \citet[pp.~298--300]{OudizSachs1985} solve a special case of their open-loop game analytically, one in which the exchange rate is no longer forward-looking, and give a sufficient condition for one stable and one unstable root; they judge the general case too high-dimensional to analyze. \citet[p.~21]{Coenen2008} attribute the failure of interest-rate strategies to \citet{BlakeWestaway1995}.

Existence of open-loop Nash equilibria in linear-quadratic differential games is characterized in control theory through invariant subspaces of a Hamiltonian-like matrix \citep{EngwerdaWeeren1995, EngwerdaSalmah2008}. These results assume backward-looking states and leave conditions on primitives open. For discretionary policy, \citet{BlakeKirsanova2012} show that linear-quadratic rational-expectations models can have multiple equilibria; for open-loop Nash games in \(\beta\)-self-adjoint economies, we find that equilibria can fail to exist but cannot be multiple. Our counting builds on the winding-number view of determinacy: \citet{Onatski2006} gives a winding-number criterion for existence and uniqueness in linear rational-expectations models, and \citet{AlSadoon2018} obtains such conditions from a generalized Wiener--Hopf factorization; \citet{AlSadoon2026} characterizes the full set of covariance-stationary solutions in the frequency domain. We apply this view to the Nash system and split its determinacy gap into parts computed from the best-response problems, the joint peg and the cross effects, the last of which is itself a winding number. Our contribution is to locate the failure in economically interpretable objects when the private sector is forward looking. Finally, cognitive discounting \citep{Gabaix2020} and related forms of myopia \citep{AngeletosLian2018} weaken the effects of expected future policy, and cognitive discounting changes determinacy conditions in models with a single policymaker \citep{IdaKaminoyama2025} and how the evidence on passive monetary policy before 1979 is read \citep{IlabacaMeggioriniMilani2020}; in policy games, the same departure from discounting at the policymakers' rate is one of the features that make indeterminacy possible.

The rest of the paper is organized as follows. Section 2 sets up the game. Section 3 proves the identity and the decomposition. Sections 4 and 5 study the two types of failure. Sections 6 and 7 apply the results, Section 8 turns to economies outside the \(\beta\)-self-adjoint class, and Section 9 concludes.

\hypertarget{sec-setup}{%
\section*{2. The policy game}\label{sec-setup}}
\addcontentsline{toc}{section}{2. The policy game}

\textbf{Private sector.} Let \(y_t \in \mathbb{R}^n\) collect all endogenous variables. They split into \(n_x\) non-instrument variables \(x_t\) and the instruments of \(N\) policymakers, \(u_t = (u_{1,t}, \dots, u_{N,t})\), where \(u_{k,t} \in \mathbb{R}^{m_k}\) and \(\sum_k m_k = n - n_x\). The private sector is described by \(n_x\) linear equations,

\[
A_- y_{t-1} + A_0 y_t + A_+ E_t y_{t+1} = 0,
\tag{1}
\]
obtained, for example, by linearizing a DSGE model around a steady state. We write \(A(z) = A_- z^{-1} + A_0 + A_+ z\), where \(z^{-1}\) and \(z\) stand for lags and leads. In a model without uncertainty, a candidate path \(y_t = z^t v\) solves (1) if and only if \(A(z) v = 0\).

\textbf{Policymakers.} Policymaker \(k\) chooses the whole path of its instrument \(\{u_{k,t}\}\) at date 0 and commits to it. It takes the paths of the other policymakers' instruments as given (open-loop Nash) and, with the common discount factor \(\beta \in (0, 1)\), minimizes

\[
\sum_{t \ge 0} \beta^t \tfrac12\, y_t' Q_k\, y_t
\tag{2}
\]
subject to (1) at every date. Here \(Q_k\) is the second-order term of \(k\)'s objective, including multipliers times the curvature of the private equations when (1) is a linearization. The curvature of forward-looking equations also adds products of variables at adjacent dates, \(y_t' Q_{k,+} y_{t+1}\); then \(Q_k y_t\) in (3) below stands for \(Q_{k,0} y_t + Q_{k,+} y_{t+1} + \beta^{-1} Q_{k,+}' y_{t-1}\). For paths \(y_t = z^t v\) this is \(Q_k(z) v\) with \(Q_k(z) = Q_{k,0} + Q_{k,+} z + \beta^{-1} Q_{k,+}' z^{-1}\), which satisfies \(Q_k(1/(\beta z))' = Q_k(z)\) (the Hessian property). Without adjacent-date terms, \(Q_k(z) = Q_k\). Policymaker \(k\)'s Lagrangian adds \(\sum_t \beta^t \mu_{k,t}' (A_- y_{t-1} + A_0 y_t + A_+ y_{t+1})\). Its first-order conditions are taken with respect to every element of \(y_t\) except the other policymakers' instruments:

\[
\big[\, Q_k y_t + A_0' \mu_{k,t} + \beta A_-' \mu_{k,t+1} + \beta^{-1} A_+' \mu_{k,t-1} \,\big]_{\text{rows of } x \text{ and } u_k} = 0.
\tag{3}
\]

This is the concept used by \citet{BodensteinGuerrieriLaBriola2019} and \citet{Coenen2008}. Open-loop Nash keeps each policymaker's commitment, so comparing it with the cooperative Ramsey plan isolates the effect of cooperation from that of commitment.

\textbf{The Nash system and its gap.} Stacking (1) and (3) for \(k = 1, \dots, N\) gives a linear system in \(w_t = (y_t, \mu_{1,t}, \dots, \mu_{N,t})\) with one lead and one lag. Write it as \(P(z) w = 0\) for paths \(w_t = z^t w\). The system has dimension \(d = n + N n_x\). Its initial conditions are the lagged states and the multipliers of date \(-1\), which are zero under open-loop commitment. Written in \((w_t, w_{t-1})\), the system has \(2d\) generalized eigenvalues, and all components of \(w_{t-1}\) are predetermined; a component that does not enter with a lag contributes a root at zero. A bounded solution exists for every initial condition, and is unique, when exactly \(d\) eigenvalues lie inside the unit circle and the stable subspace maps one-to-one onto the predetermined components \citep{BlanchardKahn1980, Klein2000, Sims2002}. We call the second requirement the rank condition. It does not follow from the count: a system that splits into two autonomous blocks can have one stable root too many in one block and one too few in the other. We define the gap
\[
D = \#\{\lambda : |\lambda| < 1\} - d .
\]
Under the rank condition, \(D = 0\) means a unique equilibrium and \(D > 0\) indeterminacy of dimension \(D\). When \(D < 0\), stable roots are missing, the Blanchard--Kahn conditions fail, and no bounded path exists for generic values of the predetermined components; this is what we mean by \emph{non-existence} and by ``no bounded equilibrium'' throughout. For \(D \ne 0\) the rank condition requires the map from the stable subspace to the predetermined components to have full column rank if \(D < 0\) and full row rank if \(D > 0\). In the game the multipliers of date \(-1\) are zero, so its initial conditions form a subspace of all values of the predetermined components. For \(D < 0\), ruling out a bounded path from these initial conditions requires in addition that the image of the stable subspace not contain them, which we do not check. Our identities concern the count. An equilibrium is a bounded path, as in \citet{BlanchardKahn1980}, because the linear approximation is valid only near the steady state; we therefore count roots inside the unit circle.\footnote{Paths that grow more slowly than \(\beta^{-1/2}\) would keep the discounted losses finite, but they leave the region where the approximation holds; with that criterion the ring terms \(a_J\) and \(r\) below would change. \citet[p.~138, fn. 13]{Leeper1991} makes the same choice of the unit circle and notes the \(\beta^{-1/2}\) alternative for linear-quadratic models, and \citet[p.~12, fn. 5]{HansenSargent1980} allow exogenous processes in a discounted linear-quadratic problem to grow at rates below \(\beta^{-1/2}\).}

\textbf{The joint peg.} Fix all instruments at their steady-state values. The private sector is then the system \(A_J(z)\, x = 0\), where \(A_J\) collects the columns of \(A\) for \(x\). Its adjoint at discount \(\beta\) is \(\tilde A_J(z) := A_J(1/(\beta z))'\). This is the system that the multipliers of each policymaker solve when \(x\) is free and the instruments are pegged. We write \(D_J\) for the gap of the adjoint system, counted with the boundary \(1/\beta\),
\[
D_J = \#\{\text{roots of } A_J \text{ with } |\lambda| > 1/\beta, \text{ including infinite roots}\} - n_x ,
\]
and \(a_J\) for the number of roots of \(A_J\) in the \emph{ring} (annulus) \(1 < |\lambda| < 1/\beta\).

\textbf{The cross-effect matrix.} Eliminate the multipliers and \(x\) from \(P(z)\) through the rows of \(x\) and the private equations. What remains is a square matrix \(K(z)\) of order \(\sum_k m_k\) in the instruments. Row block \(k\) is policymaker \(k\)'s first-order condition for its own instrument; column block \(j\) is the effect of policymaker \(j\)'s instrument. \(W_K\) denotes the winding number of \(\det K(z)\) around the unit circle (zeros minus poles inside).

\begin{statement}\label{asm-regular}

\textbf{Assumption (R1).} The joint peg is regular: \(\det A_J(z)\) is not identically zero.

\end{statement}

\begin{statement}\label{asm-noroots}

\textbf{Assumption (R2).} \(A_J\) has no roots on \(|\lambda| = 1\) or \(|\lambda| = 1/\beta\).

\end{statement}

\begin{statement}\label{asm-nash}

\textbf{Assumption (R3).} The Nash system is regular, \(\det P(z) \not\equiv 0\), and has no eigenvalues on the unit circle.

\end{statement}

Regularity is the solvability condition of \citet[p.~1017]{KingWatson1998} for singular systems, which allows roots at infinity. Roots on the unit circle are excluded because with them a covariance-stationary solution generally does not exist \citep[Theorem 4]{AlSadoon2026}.

\textbf{Exact and numerical results.} Theorem 1, Corollary 1, Theorem 2 and the propositions below are exact under their stated assumptions. Our applications also rely on properties that we verify numerically, at the parameterizations listed in Table 2, rather than derive: the rank condition; well-posed best-response problems (apart from ring roots of the joint peg) in the two-country and monetary--fiscal games; and, in the two-country economy, the single sign change behind the period-two test. Appendix B.5 describes these exercises.

\hypertarget{sec-counting}{%
\section*{3. A counting identity}\label{sec-counting}}
\addcontentsline{toc}{section}{3. A counting identity}

\begin{statement}\label{thm-count}

\textbf{Theorem 1.} Under (R1)--(R3),
\[
\det P(z) = \pm \big(\det \tilde A_J(z)\big)^{N} \det A_J(z)\, \det K(z),
\tag{4}
\]
and therefore
\[
D = (N - 1)\, D_J - a_J + W_K .
\tag{5}
\]

\end{statement}

\emph{Proof.} (i) \emph{Factorization.} Order the rows of \(P(z)\) as (policymakers' \(x\)-rows, private equations, policymakers' own-instrument rows) and the columns as \((\mu_1, \dots, \mu_N, x, u)\). The leading block is block upper triangular, with \(N\) copies of \(\tilde A_J(z)\) and one \(A_J(z)\) on the diagonal. The Schur complement of this block is \(K(z)\). This gives (4); reordering rows changes only the sign.

\emph{(ii) Counting.} The number of eigenvalues of the Nash system inside the unit circle equals \(d + W(\det P)\), where \(W\) is the winding number around \(|z| = 1\). Since \(D\) is this number minus \(d\) (Section 2), \(D = W(\det P)\). By (4), \(W(\det P) = N\, W(\det \tilde A_J) + W(\det A_J) + W_K\).

\emph{(iii) Each factor.} \(z^{n_x} \det A_J(z)\) is a polynomial whose zeros are the finite roots of \(A_J\). Hence \(W(\det A_J) = n_{\text{in}} - n_x\), where \(n_{\text{in}}\) counts roots with \(|\lambda| < 1\). The zeros of \(z^{n_x} \det \tilde A_J(z)\) are \(1/(\beta\lambda)\) for the roots \(\lambda\) of \(A_J\), with infinite roots mapped to zero. Hence \(W(\det \tilde A_J) = n_{\text{out}} + n_\infty - n_x = D_J\), where \(n_{\text{out}}\) counts finite roots with \(|\lambda| > 1/\beta\) and \(n_\infty\) the infinite roots.

\emph{(iv) Summing.} By Assumption (R1), \(A_J\) has \(2n_x\) roots, including infinite ones, and by Assumption (R2) none lies on the two circles. Hence \(n_{\text{in}} + a_J + n_{\text{out}} = 2 n_x - n_\infty\), so \(W(\det A_J) = -D_J - a_J\). Then \(D = N D_J - D_J - a_J + W_K\). \(\square\)

By (4), given Assumption (R1), the regularity of the Nash system in Assumption (R3) is equivalent to \(\det K(z) \not\equiv 0\). The identity is exact, including zero and infinite roots, which step (iii) counts. Roots of \(A_J\) between \(1\) and \(1/\beta\) lie outside the unit circle for both \(A_J\) and its adjoint, so they enter neither winding number; this is the source of the term \(-a_J\).

\hypertarget{sec-decomposition}{%
\subsection*{3.1 Best responses and cross effects}\label{sec-decomposition}}
\addcontentsline{toc}{subsection}{3.1 Best responses and cross effects}

Theorem 1 applies to any number of policymakers, including one. Consider policymaker \(k\)'s \emph{best-response problem}: \(k\) optimizes, and all other instruments are held at their steady-state values. This problem has the same joint peg \(A_J\), and its cross-effect matrix is the diagonal block \(K_{kk}\) of \(K\). Theorem 1 with \(N = 1\) gives \(W(\det K_{kk}) = D_k^{BR} + a_J\), where \(D_k^{BR}\) is the gap of \(k\)'s best-response problem. Substituting into (5) yields the following decomposition.

\begin{statement}\label{cor-decomp}

\textbf{Corollary 1 (three-part decomposition).} Under (R1)--(R3),
\[
D = \sum_{k=1}^{N} D_k^{BR} + (N-1)\,(D_J + a_J) + W_{\times},
\qquad W_{\times} := W_K - \sum_{k=1}^{N} W(\det K_{kk}) .
\tag{6}
\]

\end{statement}

In words: the game inherits the failure of the joint peg with the sign reversed (too many stable roots under the peg become too few in the game), once for each policymaker beyond the first. To this it adds what goes wrong in each policymaker's own problem and what the policymakers do to each other. The joint-peg term depends only on the private sector: \(D_J + a_J = \#\{|\lambda| > 1\} - n_x\) counts the explosive roots of the joint peg, including those in the ring \(1 < |\lambda| < 1/\beta\), in excess of the number required. The cross-effect term \(W_\times\) vanishes when \(K\) is block diagonal.

When best responses are well posed (\(D_k^{BR} = 0\)), two ways for the game to fail remain, the two types named in the introduction. \textbf{Type (i)}: the joint-peg term is nonzero (Section 4). \textbf{Type (ii)}: the cross-effect term is nonzero (Section 5). Best responses are well posed at every calibration of the grid of Section 6 and in every draw of Table 1, except that a root of the joint peg in the ring \(1 < |\lambda| < 1/\beta\) shifts one best-response gap and the joint-peg term in opposite directions (Section 7). With \(N\) policymakers the two shifts cancel when \(\sum_k D_k^{BR} = -(N - 1)\,a_J\).

The cross-effect term vanishes whenever cross effects are small relative to own effects. Write \(K_d = \operatorname{diag}(K_{11}, \dots, K_{NN})\) and \(K_{\text{off}} = K - K_d\).

\begin{statement}\label{prp-smallcross}

\textbf{Proposition 1 (small cross effects).} Suppose \(\det K_{kk}(z) \neq 0\) on the unit circle for every \(k\), and let \(M(z) = K_d(z)^{-1} K_{\text{off}}(z)\). If, for every \(z\) on the unit circle, \(M(z)\) has no eigenvalue in \((-\infty, -1]\), then \(W_\times = 0\). In particular, \(W_\times = 0\) if the spectral radius of \(M(z)\) is below one on the unit circle. With two policymakers and scalar instruments, the condition is that the cross-effect ratio
\[
c(z) = \frac{K_{12}(z)\, K_{21}(z)}{K_{11}(z)\, K_{22}(z)}
\tag{7}
\]
takes no value in \([1, \infty)\) on the unit circle.

\end{statement}

\emph{Proof.} Since \(\det K = \det K_d \cdot \det(I + M)\), winding numbers add and \(W_\times = W(\det(I + M))\). For \(t \in [0, 1]\), the eigenvalues of \(I + tM(z)\) are \(1 + t\xi\) for the eigenvalues \(\xi\) of \(M(z)\), which vanish only if \(\xi = -1/t \le -1\). Under the condition, \(\det(I + tM)\) does not vanish on the circle for any \(t\), so its winding number does not change with \(t\) and equals its value at \(t = 0\), which is zero. With two scalar instruments, the eigenvalues of \(M\) are \(\pm\sqrt{c}\) and \(\det(I + tM) = 1 - t^2 c\). \(\square\)

Type (ii) failures thus require a frequency at which cross effects are large relative to own effects: with two scalar instruments, a point of the unit circle at which the cross-effect ratio \(c(z)\) is real and at least one. Proposition 3 below locates this frequency in \(\beta\)-self-adjoint economies; Proposition 1 does not require that structure.

The cross-effect matrix has a simple structure, which Sections 4 and 5 use.

\begin{statement}\label{lem-K}

\textbf{Lemma 1 (structure of K).} Let \(T(z)\) map the instruments into all variables through the private sector, so that \(A(z) T(z) = 0\) with an identity on the instrument rows, and let \(s = 1/(\beta z)\). Then
\[
K_{kj}(z) = T_k(s)'\, Q_k(z)\, T_j(z),
\tag{8}
\]
where \(T_k\) is the block of columns of \(T\) for \(k\)'s instruments. On the circle \(|z| = 1/\sqrt{\beta}\), where \(s = \bar z\), each diagonal block \(K_{kk}\) is Hermitian.

\end{statement}

The proof is in Appendix A.1. The formula reads from the right: \(T_j(z)\) is the response of the economy to \(j\)'s instrument, \(Q_k(z)\) turns it into the change in \(k\)'s marginal losses, and \(T_k(s)'\) weights that change by how much \(k\)'s own instrument moves each variable. Its argument is \(s\) rather than \(z\) because an instrument announced for date \(t\) also moves forward-looking variables at earlier dates, whose losses are discounted less.

\hypertarget{sec-type-i}{%
\section*{4. Type (i): the joint peg}\label{sec-type-i}}
\addcontentsline{toc}{section}{4. Type (i): the joint peg}

Type (i) failures come from the private sector alone. They are easiest to see when the policymakers' economies are only weakly linked.

\begin{statement}\label{prp-weak}

\textbf{Proposition 2 (weak interdependence).} Suppose the private sector consists of \(N\) country blocks linked by terms of order \(\gamma\), that the coefficients of the Nash system are continuous in \(\gamma\), and that at \(\gamma = 0\) policymaker \(k\)'s objective depends only on the variables of block \(k\), each policymaker's best-response problem is well posed, and the joint peg has no roots with \(1 \le |\lambda| \le 1/\beta\). Let \(d_j\) be country \(j\)'s counterpart of \(D_J\): the number of roots of its pegged system with \(|\lambda| > 1/\beta\), including infinite roots, minus the number of its non-instrument variables. Then, for \(\gamma\) small enough,
\[
D = (N - 1) \sum_{j=1}^{N} d_j .
\tag{9}
\]

\end{statement}

\emph{Proof.} At \(\gamma = 0\) the joint peg is block diagonal, so \(D_J = \sum_j d_j\) and \(a_J = 0\). Policymaker \(k\)'s instrument moves only block \(k\), and its objective, including the curvature terms, involves only block \(k\), so \(K\) is block diagonal by Lemma 1 and \(W_\times = 0\). With \(D_k^{BR} = 0\), Corollary 1 gives (9) at \(\gamma = 0\). The roots of the Nash system are continuous in \(\gamma\), and by Assumption (R3) none lies on the unit circle at \(\gamma = 0\), so the count is unchanged for small \(\gamma\). \(\square\)

With two countries, (9) reads \(D = d_1 + d_2\). In the two-country model of Section 6, where \(\gamma\) is openness (one minus home bias in consumption), the terms of trade enter each country's welfare with weight of order \(\gamma\), so the assumption on objectives, which concerns \(\gamma = 0\) only, holds.

\begin{statement}\label{cor-interest}

\textbf{Corollary 2 (interest-rate strategies).} Let \(N \ge 2\), and let at least one policymaker use the nominal interest rate as its instrument. Suppose that with all instruments pegged the private sector inherits the Sargent--Wallace indeterminacy of the interest-rate peg, \(D_J < 0\), because no other pegged instrument supplies the missing explosive root, and that the joint peg has no root in the ring (\(a_J = 0\)). Suppose also that every best-response problem is well posed (\(D_k^{BR} = 0\)) and that the condition of Proposition 1 holds. Then \(D = (N - 1)\,D_J < 0\): the open-loop Nash game has no bounded equilibrium.

\end{statement}

The assumptions on best responses and cross effects reduce (6) to its joint-peg term. What the corollary adds is the direction of the failure: the indeterminacy of the private sector under an interest-rate peg becomes non-existence in the game, because the joint-peg term counts explosive roots while \(D\) counts stable ones, and the term enters (6) with a positive weight. The shadow values of the private sector's forward-looking equations start from zero and are carried forward, so a direction that dies out in the private sector explodes in them.

In the two-country model, an interest-rate peg in both countries gives \(D = -2\) at small \(\gamma\), by Proposition 2 with \(d_1 = d_2 = -1\). In the monetary--fiscal game of Section 7, a debt root above \(1/\beta\) supplies the missing root.

This agrees with the finding of \citet{BodensteinGuerrieriLaBriola2019} that interest-rate strategies fail, and it makes precise a conjecture of \citet[fn. 10]{Coenen2008}: each central bank's best response restores a saddle path given the other's interest rate, but the two together produce too many unstable roots. \citet{BodensteinGuerrieriLaBriola2019} describe the failure as indeterminacy. In both of their models, at their calibrations, we find that it is non-existence: \(D = -2\) when both central banks set interest rates, \(D = -1\) when only one does, and \(D = -1\) in their model with banks when the central bank sets the interest rate and the regulator the tax on banks. With the instruments they use (inflation rates, and inflation with the tax on banks), both games have a unique equilibrium. In each case \(D\) equals the joint-peg term \(D_J + a_J\), so the failure can be read off the private sector alone (Appendix B.1). We therefore read their ``indeterminacy'' as a failure of the Blanchard--Kahn conditions in the direction of non-existence.

\hypertarget{sec-type-ii}{%
\section*{5. Type (ii): cross effects}\label{sec-type-ii}}
\addcontentsline{toc}{section}{5. Type (ii): cross effects}

The structure of \(K\) in Lemma 1 suggests a class of economies in which the cross-effect term has a particular form.

\begin{statement}\label{dfn-selfadjoint}

\textbf{Definition 1 (β-self-adjoint economy).} An economy is \(\beta\)-self-adjoint if its variables split into \emph{rate variables} and \emph{level variables} such that, with \(\Psi(z) = \operatorname{diag}(1 \text{ for rate variables},\ 1/(1 - z^{-1}) \text{ for level variables})\):

\begin{enumerate}
\def\labelenumi{(\alph{enumi})}
\item
  after a diagonal row scaling \(\Lambda(z)\) whose entries are integer powers of \(1 - z^{-1}\), the private system \(\hat A(z) = \Lambda(z) A(z) \Psi(z)\) is invariant under \(z \mapsto 1/(\beta z)\);
\item
  \(\Psi(1/(\beta z))'\, Q_k(z)\, \Psi(z)\) is a symmetric matrix for each \(k\).
\end{enumerate}

\end{statement}

In a New Keynesian economy, inflation rates are rate variables, and quantities and relative prices are level variables. Forward-looking pricing discounted at \(\beta\) enters through \(h(z) = (1 - \beta z)(1 - z^{-1})\), which is invariant under \(z \mapsto 1/(\beta z)\). Static equations and the accumulation of relative prices have constant coefficients in these variables. The household Euler equation is not of this form, but with inflation instruments it can be dropped: the nominal interest rate enters only the Euler equation and no objective, so the multiplier on that equation is zero and the pair (equation, interest rate) leaves the Nash system without changing its other roots. With an interest-rate instrument the equation stays, so games in interest rates lie outside the class. For the model of Section 6, Appendix B.1 shows why both conditions hold and verifies condition (b) and the conclusions of Theorem 2 numerically.

\begin{statement}\label{thm-selfadjoint}

\textbf{Theorem 2.} In a \(\beta\)-self-adjoint economy satisfying (R1)--(R3), \(K(1/(\beta z)) = K(z)\) if all instruments are rate variables or all are level variables, and \(K(1/(\beta z)) = C(z) K(z) C(z)^{-1}\) if both kinds occur, where \(C(z)\) is diagonal with entry \(1\) for an instrument that is a rate variable and \((1 - z^{-1})/(1 - \beta z)\) for one that is a level variable, so \(\det K\) is invariant in either case; the roots of the Nash system come in pairs \(\lambda \leftrightarrow 1/(\beta\bar\lambda)\) (a root at \(0\) is paired with a root at \(\infty\)), and \(D \le 0\). Under the rank condition, open-loop Nash equilibria can fail to exist but are never indeterminate.

\end{statement}

\emph{Proof.} Appendix A.2 shows that \(\det K\) and \(\det A_J\) are invariant under \(z \mapsto 1/(\beta z)\). Since \(\tilde A_J(z) = A_J(1/(\beta z))'\), (4) then gives \(\det P(1/(\beta z)) = \det P(z)\). Hence, if \(\lambda\) is a finite nonzero root of the Nash system, so is \(1/(\beta\lambda)\), with the same multiplicity, and there are as many roots at \(0\) as at \(\infty\). Because the coefficients are real, the roots can be paired as \((\lambda, 1/(\beta\bar\lambda))\); a root on the circle \(|z| = 1/\sqrt\beta\) is its own partner and is unstable. The two members of any other pair have a product of modulus \(1/\beta > 1\), so at most one of them is stable, and a root at \(\infty\) is unstable: a pair can supply too few stable roots, never too many. The number of stable roots is therefore at most half of the \(2d\) roots, counting those at \(0\) and \(\infty\). Half of them, \(d\), is the number required, so \(D \le 0\). \(\square\)

In a single-agent discounted linear-quadratic problem, the characteristic roots come in pairs \(\lambda\) and \(1/(\beta\lambda)\) \citep[pp.~12--13]{HansenSargent1980}. Theorem 2 says that this pairing survives in the Nash system of a \(\beta\)-self-adjoint economy, although each policymaker optimizes over its own instrument only.

\begin{statement}\label{rmk-breakers}

\textbf{Remark 1 (what breaks the structure).} Definition 1 requires that, once levels are written in rates of change, leads and lags enter the private equations in pairs, the lead with weight \(\beta\) relative to the lag. This fails in three ways: the lead has another weight (firms that discount at a rate other than \(\beta\), for example under cognitive discounting \citep{Gabaix2020}); a lag has no matching lead (consumption habits, government debt, bank capital, unlike relative prices, which only accumulate inflation rates); or a lead has no matching lag (the household Euler equation, whenever it cannot be dropped: with interest-rate instruments, or when the interest rate enters marginal cost through a cost channel). Condition (b) fails when an objective contains the product of a rate variable and a level variable at the same date, such as inflation times the output gap. The first two of the three ways can produce indeterminacy (Section 8, Section 7). Including other countries' variables in an objective does not by itself break the structure.

\end{statement}

\begin{statement}\label{asm-circle}

\textbf{Assumption (R4).} The joint peg has no roots on the circle \(|z| = 1/\sqrt{\beta}\).

\end{statement}

Assumption (R4) ensures that roots of the Nash system on this circle are zeros of \(\det K\). It holds whenever \(a_J = 0\), as in the two-country economy, because the circle lies inside the ring.

\begin{statement}\label{prp-period2}

\textbf{Proposition 3 (period-two test).} In a \(\beta\)-self-adjoint economy satisfying Assumption (R4), let \(f\) be the number of roots of the Nash system on the circle \(|z| = 1/\sqrt\beta\), counted with multiplicity, and \(r\) the number of root pairs with both members in the ring \(1 < |\lambda| < 1/\beta\). Then
\[
D = -\tfrac{f}{2} - r .
\tag{10}
\]
On that circle \(z = e^{i\theta}/\sqrt\beta\), the function \(h(z)\) defined above takes the real values \(h = 1 + \beta - 2\sqrt{\beta}\cos\theta\), and \(\det K\) is a real function of \(h\) alone, written \(\det\mathcal K(h)\). If \(\det \mathcal K(h)\) changes sign \(\ell\) times on the open interval \(\big((1 - \sqrt\beta)^2, (1 + \sqrt\beta)^2\big)\), then \(f \ge 2\ell\) and \(D \le -\ell\), with equality if and only if \(f = 2\ell\) and \(r = 0\).

\end{statement}

\emph{Proof.} By Theorem 2, roots off the circle come in pairs \((\lambda, 1/(\beta\bar\lambda))\). Let \(\lambda\) be the smaller member, \(|\lambda| < 1/\sqrt\beta\). Its partner is unstable, so the pair contributes one stable root if \(|\lambda| < 1\) and none if \(1 < |\lambda| < 1/\sqrt\beta\), in which case both members lie in the ring. Roots on the circle lie outside the unit circle and are unstable. Counting gives (10). That \(\det K\) is a real function of \(h\) on the circle follows from its invariance (Appendix A.2). Under Assumption (R4), roots on the circle are zeros of \(\det K\). A sign change of \(\det\mathcal K\) at an interior \(h^*\) gives zeros of \(\det K\) at \(\theta = \pm\theta^*\), so \(f \ge 2\ell\). \(\square\)

The equality conditions fail only in special cases: when \(\det\mathcal K\) touches zero without changing sign, when it vanishes at an end of the interval, or when the joint peg or \(\det K\) has roots in the ring. Counting \(\ell\) requires \(\det\mathcal K\) on the whole interval. If \(\det\mathcal K\) changes sign at most once and vanishes at neither end, it is enough to compare its signs at the two ends: frequency zero (\(z = 1/\sqrt\beta\), \(h = (1 - \sqrt\beta)^2\)) and the frequency of a two-period oscillation (\(z = -1/\sqrt\beta\), \(h = (1 + \sqrt\beta)^2\)). Then \(\ell = 1\) exactly when the two signs differ. We call this comparison the \emph{period-two test}: in the two-country economy of Section 6 the sign at frequency zero does not change with the trade elasticity, and the sign change, when it occurs, comes from the period-two end; both properties are verified numerically on the grid used there, where \(\varphi = 1\) (Appendix B.5). The zero of \(\det\mathcal K\) that this sign change creates lies inside the interval, so the corresponding roots on the circle need not be at the period-two point.

\hypertarget{sec-two-country}{%
\section*{6. Application: a two-country New Keynesian economy}\label{sec-two-country}}
\addcontentsline{toc}{section}{6. Application: a two-country New Keynesian economy}

\textbf{Model.} The economy has two symmetric countries with complete markets and Rotemberg price adjustment (cost parameter \(\kappa_R\)). Home bias in consumption is \(1 - \gamma\), so \(\gamma\) measures openness; it is the \(\gamma\) of Proposition 2 in this model. \(\eta\) is the elasticity of substitution between home and foreign goods, and \(\sigma\) is the inverse intertemporal elasticity. Households have utility \(c^{1-\sigma}/(1-\sigma) - \chi n^{1+\varphi}/(1+\varphi)\), where \(\varphi\) is the inverse Frisch elasticity of labor supply; \(\epsilon\) is the elasticity of substitution between the varieties of a good; and a production subsidy offsets the steady-state markup. Each central bank maximizes the welfare of its own country's households, so \(Q_k\) is the second-order term of that welfare objective together with the curvature of the private equations. It chooses either CPI inflation or producer-price (PPI) inflation as its instrument. Firms discount at the policymakers' \(\beta\), and the economy is \(\beta\)-self-adjoint, with inflation rates as rate variables and output and relative prices as level variables (Appendix B.1). We compute the game on a grid of 144 calibrations, 72 for each instrument: \(\sigma \in \{1, 2, 4\}\), \(\gamma \in \{0.05, 0.15, 0.3, 0.45\}\), \(\eta \in \{0.5, 1.5, 3, 5, 8, 12\}\), with \(\kappa_R = 100\) and \(\varphi = 1\). At \(\epsilon = 11\), \(\kappa_R = 100\) gives the Phillips curve the slope of a Calvo model in which a price stays fixed with probability of about 0.73 per period.

\textbf{Type (i) is absent.} Pegging both countries' inflation rates leaves a determinate private sector: \(D_J = a_J = 0\) on the whole grid, for both CPI and PPI instruments. Each central bank's best-response problem is well posed. By Corollary 1, \(D = W_\times\).

\textbf{Type (ii) and the period-two test.} By symmetry, \(K\) has equal diagonal and equal off-diagonal entries, so \(\det K = (K_{11} + K_{12})(K_{11} - K_{12})\). At \(z = -1/\sqrt\beta\) the period-two test of Proposition 3 reduces to the sign of one of the two blocks: the difference block for CPI instruments and the sum block for PPI instruments. The sum block governs movements of the two instruments in the same direction (world movements) and the difference block movements in opposite directions (relative movements). In the sticky-price limit (\(\kappa_R \to \infty\)), the test signals that the CPI game has no bounded equilibrium if and only if
\[
\Omega > \sigma + (1 + \varphi)(1 - 2\gamma),
\quad\text{equivalently}\quad
\eta > \eta^*_{\mathrm{CPI}} = \frac{\sigma + (\varphi + 2\gamma)(1 - 2\gamma)}{4\gamma(1 - \gamma)\sigma},
\tag{11}
\]
where \(\Omega = 1 + 4\gamma(1 - \gamma)(\eta\sigma - 1)\) rises with the trade elasticity; \(\Omega - 1\) measures expenditure switching beyond the Cole--Obstfeld case \(\eta\sigma = 1\) \citep{ColeObstfeld1991}, weighted by openness. As \(\gamma \to 0\), \(\eta^*_{\mathrm{CPI}} \to \infty\), so the closed economy never fails, as Proposition 2 implies; with no home bias (\(\gamma = 1/2\)), the condition reduces to \(\eta > 1\). For CPI instruments in this limit, the trade elasticity enters only the difference block, where the terms of trade act (Appendix B.2).

Beyond the boundary, at period two the other country's instrument moves home welfare at the margin more than the home instrument does: one block keeps its sign and the other changes it, so \(\det K = K_{11}^2 - K_{12}^2 < 0\) and \(|K_{12}| > |K_{11}|\) at that frequency (Appendix B.2). Why CPI instruments fail first is our interpretation rather than a result: CPI instruments are tied to the terms of trade through import prices, so expenditure switching feeds back on them more directly than on PPI instruments. For PPI instruments, the boundary \(\eta^*_{\mathrm{PPI}}\) is the unique positive root of a quadratic in \(\eta\), given for \(\varphi = 1\) in Appendix B.2 with the derivation of (11); it is 1.8 to 3.9 times \(\eta^*_{\mathrm{CPI}}\) for \(\sigma\) between 1 and 4 and \(\gamma\) between 0.15 and 0.45. The period-two test agrees with the computed \(D\) at all 144 calibrations of the grid, where \(\varphi = 1\); for \(\varphi < 1\) the whole interval must be checked (Appendix B.2). Figure 1 shows the test at work: as \(\eta\) rises, \(\det\mathcal K\) keeps its sign at frequency zero and changes sign at the period-two end.

\begin{figure}[t]
\centering

\includegraphics[width=0.75\textwidth,height=\textheight]{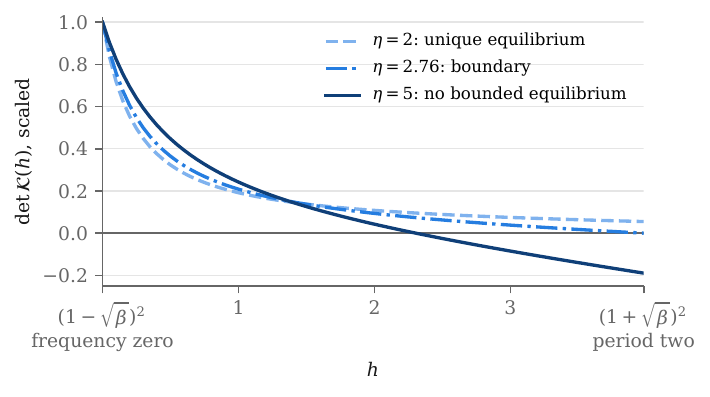}

\caption{\emph{Figure 1.} The period-two test for CPI instruments: \(\det\mathcal K(h)\) on the circle \(|z| = 1/\sqrt\beta\), divided by its absolute value at frequency zero, for \(\sigma = 2\), \(\gamma = 0.3\), \(\kappa_R = 100\) and \(\varphi = 1\). Below the boundary \(\eta = 2.76\) the two ends have the same sign and \(D = 0\); above it, for the values shown, they differ and \(D = -1\). The code for this figure was written with Claude (Anthropic).}\label{fig-detk}

\end{figure}

The curvature of labor disutility matters. A larger \(\varphi\), that is, a less elastic labor supply, raises \(\eta^*_{\mathrm{CPI}}\), and for \(\varphi(\varphi - 1) > \sigma\) we find no PPI boundary in the sticky-price limit (Appendix B.2). Away from the limit the effect is stronger. At \(\kappa_R = 100\), the CPI game has no bounded equilibrium at 27 of the 72 calibrations and the PPI game at 9 of 72 when \(\varphi = 1\), but neither fails at any of them when \(\varphi\) is 2, 3 or 5. At \(\kappa_R = 1000\) and \(\varphi = 2\) the numbers are 35 and 2.

\citet{Pappa2004} finds that the costs of non-cooperation are sensitive to the same parameters, the intertemporal and international demand elasticities and openness; here they decide whether the non-cooperative benchmark exists at all. In this model \(\eta\) is the elasticity between home and imported goods, which estimates often find smaller than the elasticity between foreign sources of imports \citep{FeenstraLuckObstfeldRuss2018}, although in their own U.S. sample the two do not differ significantly for two-thirds to three-quarters of goods. Whether a calibration lies near the boundary therefore depends on which of the two elasticities it takes \(\eta\) from. At \(\gamma = 0.4\), \(\sigma = 2\) and \(\varphi = 1\), for example, (11) gives \(\eta^*_{\mathrm{CPI}} \approx 1.23\).

\begin{figure}[t]
\centering

\includegraphics[width=1\textwidth,height=\textheight]{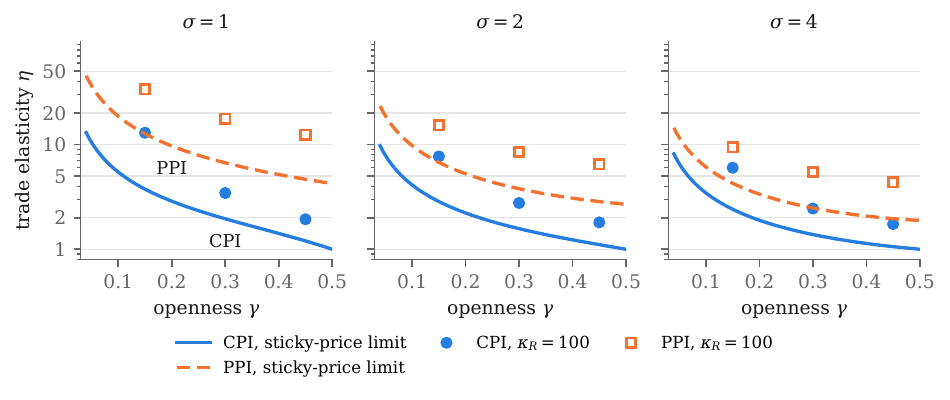}

\caption{\emph{Figure 2.} Existence of open-loop Nash equilibria, by openness \(\gamma\) and trade elasticity \(\eta\), for \(\varphi = 1\). Lines and markers show the lowest \(\eta\) at which the game has no bounded equilibrium. Lines: the sticky-price limit, (11) for CPI instruments (solid) and the positive root of the corresponding quadratic for PPI instruments (dashed). Circles (CPI) and squares (PPI): numerically computed boundaries at \(\kappa_R = 100\) for \(\gamma \in \{0.15, 0.3, 0.45\}\). The vertical axis is logarithmic. The code for this figure was written with Claude (Anthropic).}\label{fig-boundary}

\end{figure}

Figure 2 plots the two boundaries. The sticky-price limit is accurate: at \(\kappa_R = 10^4\) the numerical boundaries lie within 1\% of (11) and its PPI counterpart (Appendix B.5). More flexible prices (\(\kappa_R = 100\)) raise the boundaries by a factor of 1.6 to 3.5, and CPI instruments still fail first at every point of the figure. Away from the limit, existence can return at very high trade elasticities: at \(\kappa_R = 100\), \(\sigma = 1\) and \(\gamma = 0.15\), for example, the CPI game fails for \(\eta\) between 13 and 43 and not between 43 and 105.

\textbf{A larger model.} \citet[p.~29]{Coenen2008} report the opposite ranking in a larger model: in their benchmark calibration the Nash equilibrium is indeterminate under PPI strategies and saddle-path stable under CPI strategies. Here no game on the grid is indeterminate, as Theorem 2 predicts. Their model has habit formation in consumption, capital and partial indexation to past inflation, each of which breaks the structure of Definition 1, together with other features absent here, such as sticky wages.

\textbf{Incomplete markets.} Incomplete international financial markets, another feature of their model, do not produce indeterminacy here. With financial autarky, or with a single traded bond made stationary by a debt-elastic premium, no game on a grid of 27 calibrations is indeterminate, leaving aside those with roots on the unit circle, which the count does not classify (Appendix B.3). In the bond economy net foreign assets are a lagged level with their own dynamics, so Theorem 2 does not apply and the result is numerical. Incomplete markets do move the failures: those at high trade elasticities under complete markets do not occur on this grid, and failures appear instead at low trade elasticities, around or below 0.5 to 0.7. Which feature of the larger model produces the indeterminacy that \citet{Coenen2008} report remains open.

\hypertarget{sec-monetary-fiscal}{%
\section*{7. Application: monetary and fiscal policy}\label{sec-monetary-fiscal}}
\addcontentsline{toc}{section}{7. Application: monetary and fiscal policy}

\textbf{Model.} We use a closed New Keynesian model with government debt:
\[
\begin{aligned}
x_t &= x_{t+1} - \sigma^{-1}(i_t - \pi_{t+1}), \\
\pi_t &= \beta\pi_{t+1} + \kappa x_t + \nu\tau_t, \\
b_t &= \rho\, b_{t-1} - \vartheta\pi_t + \delta i_t - \tau_t .
\end{aligned}
\]
Here \(x_t\) is the output gap, \(\pi_t\) inflation, \(i_t\) the nominal interest rate, \(b_t\) real government debt, and \(\kappa\) the slope of the Phillips curve. Distortionary taxes \(\tau\) raise marginal cost (\(\nu > 0\)). The coefficient \(\rho\) is the growth factor of debt when inflation and the instruments are held fixed: \(\rho = 1/\beta - \phi_b\), where \(\phi_b\) is the automatic response of the primary surplus to debt. This response works through lump-sum taxes or transfers, so it does not enter the Phillips curve. The coefficients \(\vartheta\) and \(\delta\) measure how inflation erodes debt and how the interest rate raises its cost. The central bank minimizes \(\tfrac12(\pi^2 + \lambda_x x^2)\) and uses either the nominal rate \(i\) or inflation \(\pi\). The fiscal authority minimizes \(\tfrac12(x^2 + \lambda_\tau\tau^2 + \omega b^2)\) and uses \(\tau\).

\begin{statement}\label{prp-mf}

\textbf{Proposition 4.} Assume (R1)--(R3) and the rank condition. With \(i\) and \(\tau\) pegged, \(D_J = -1 + \mathbf{1}[\rho > 1/\beta]\). With \(\pi\) and \(\tau\) pegged, \(D_J = \mathbf{1}[\rho > 1/\beta]\). Here \(\mathbf{1}[\cdot]\) is one if the condition in brackets holds and zero otherwise. Suppose, in addition, that best responses are well posed apart from ring roots of the joint peg, \(\sum_k D_k^{BR} = -a_J\), and that cross effects are small in the sense of Proposition 1 (so that \(W_\times = 0\)). Then:

\begin{enumerate}
\def\labelenumi{(\alph{enumi})}
\item
  with an interest-rate instrument, the open-loop Nash equilibrium exists (and is unique) if and only if \(\rho > 1/\beta\);
\item
  with an inflation instrument, the equilibrium is unique if \(\rho < 1/\beta\) and indeterminate (\(D = +1\)) if \(\rho > 1/\beta\).
\end{enumerate}

\end{statement}

Debt does not enter the central bank's objective, so its shadow value \(\mu_t\), the central bank's multiplier on the debt equation, satisfies \(\mu_t = \beta\rho\,\mu_{t+1}\), like the price of an asset that pays no dividend. If \(\beta\rho < 1\), the only bounded value is zero. If \(\beta\rho > 1\), every initial value is consistent with a bounded path. This extra degree of freedom supplies the missing root when the instrument is \(i\), and is one too many when it is \(\pi\). Under the assumptions of Proposition 4, the game with \(\rho < 1/\beta\) thus repeats the pattern of Section 4, no equilibrium with an interest-rate instrument and a unique one with an inflation instrument; for \(\rho > 1/\beta\) both outcomes change. The borderline case \(\rho = 1/\beta\) is excluded by Assumption (R2).

\emph{Proof.} With \(i\) and \(\tau\) pegged, \(\det A_J(z) \propto (1 - \rho/z)\,[(1 - z)(1 - \beta z) - \kappa z/\sigma]\). The quadratic factor is positive at \(0\), negative at \(1\) and \(1/\beta\), and positive for large \(z\), so its roots satisfy \(\lambda_1 < 1 < 1/\beta < \lambda_2\): this is the Sargent--Wallace indeterminacy of the interest-rate peg. Debt contributes the root \(\rho\). With \(\pi\) and \(\tau\) pegged, \(\det A_J(z) \propto (1 - \rho/z)\,\kappa/\sigma\). Counting roots beyond \(1/\beta\), including one infinite root in the first case and three in the second, and subtracting \(n_x = 3\) gives \(D_J\). With \(N = 2\), (6) reads \(D = \sum_k D_k^{BR} + D_J + a_J + W_\times\), which equals \(D_J\) under the two assumptions. \(\square\)

The assumption on best responses concerns each policymaker's own problem with the other's instrument held fixed, and it holds in all 120 draws of Table 1. When \(1 < \rho < 1/\beta\), the debt root lies in the ring \(1 < |\lambda| < 1/\beta\) (\(a_J = 1\)). It raises the joint-peg term \(D_J + a_J\) of (6) by one, and the central bank's best-response gap is \(-1\): the central bank does not stabilize debt, and in the ring both debt and its shadow value grow. The two shifts cancel and \(D\) is the same as if the root were counted with \(D_J\) alone. For other values of \(\rho\), \(a_J = 0\) and both gaps are zero.

\begin{longtable}[]{@{}
  >{\raggedright\arraybackslash}p{(\columnwidth - 4\tabcolsep) * \real{0.3333}}
  >{\raggedright\arraybackslash}p{(\columnwidth - 4\tabcolsep) * \real{0.3333}}
  >{\raggedright\arraybackslash}p{(\columnwidth - 4\tabcolsep) * \real{0.3333}}@{}}
\caption{\emph{Table 1.} The gap \(D\) in the monetary--fiscal game: number of draws. Proposition 4 predicts the first entry of each cell. Sixty draws for each instrument (120 in all) of diagonal objectives with random weights and of random private-sector parameters, as described in Appendix B.4; \(\rho\) drawn with equal probabilities from \(\{0.9, 0.99, 1.004, 1.008, 1.03, 1.1\}\) with \(\beta = 0.99\).}\tabularnewline
\toprule\noalign{}
\begin{minipage}[b]{\linewidth}\raggedright
Central bank's instrument
\end{minipage} & \begin{minipage}[b]{\linewidth}\raggedright
\(\rho < 1/\beta\)
\end{minipage} & \begin{minipage}[b]{\linewidth}\raggedright
\(\rho > 1/\beta\)
\end{minipage} \\
\midrule\noalign{}
\endfirsthead
\toprule\noalign{}
\begin{minipage}[b]{\linewidth}\raggedright
Central bank's instrument
\end{minipage} & \begin{minipage}[b]{\linewidth}\raggedright
\(\rho < 1/\beta\)
\end{minipage} & \begin{minipage}[b]{\linewidth}\raggedright
\(\rho > 1/\beta\)
\end{minipage} \\
\midrule\noalign{}
\endhead
\bottomrule\noalign{}
\endlastfoot
Nominal interest rate \(i\) & \(D = -1\) in 38 of 38 & \(D = 0\) in 22 of 22 \\
Inflation \(\pi\) & \(D = 0\) in 26 of 34, \({D = -1}\)~in~8 & \(D = +1\) in 19 of 26, \({D = 0}\)~in~7 \\
\end{longtable}

Table 1 summarizes the condition. The 15 exceptions for the inflation instrument are exactly the draws with \(W_\times \neq 0\) (type (ii)): in each of them the cross-effect ratio (7) takes a real value of at least one on the unit circle, so the condition of Proposition 1 fails. They arise when \(\delta\sigma\nu/\kappa\) is large. With inflation held fixed, a tax increase lowers output by \(\nu/\kappa\) per unit and so raises the nominal rate and the cost of debt, which offsets its direct effect on debt. The ratio \(\delta\sigma\nu/\kappa\) exceeds 0.6 in all 15 exceptions, although a large value does not by itself imply one. In the other 105 draws the condition of Proposition 1 holds, \(W_\times = 0\), and Proposition 4 holds. For the interest-rate instrument, no draw in the table is an exception, but in a larger sample of 6,000 draws two games with strong cross effects and \(1 < \rho < 1/\beta\) have a unique equilibrium.

\emph{Relation to \citet{Leeper1991}.} The coefficient \(\rho\) is a property of the pegged system, not an equilibrium fiscal rule: the fiscal authority chooses \(\tau\) optimally, and in an equilibrium debt is stable because the authority raises taxes when debt is high. In Leeper's classification \citep[p.~138]{Leeper1991}, fiscal policy is active when the root of debt, net of the automatic response of taxes, exceeds one in absolute value, which is \(\rho > 1\) here. Our boundary is instead \(\beta\rho = 1\), because what matters in the game is the policymakers' shadow value of debt, which discounts the future at \(\beta\). Since \(\rho = 1/\beta - \phi_b\), under the assumptions of Proposition 4 an interest-rate game has an equilibrium only if \(\phi_b < 0\): the automatic part of the primary surplus must fall as debt rises, although the fiscal authority itself raises \(\tau\).\footnote{If \(\phi_b = 0\), the Nash system has a root equal to one, and the answer depends on whether paths that stay bounded without returning to the steady state are admitted; if they are, as in Section 2, the case belongs with \(\rho > 1/\beta\). If paths that grow more slowly than \(\beta^{-1/2}\) were admitted, the boundary would move from \(\rho = 1/\beta\) to \(\rho = \beta^{-1/2}\), still above Leeper's.} Thus, if the primary surplus rises with debt (\(\phi_b > 0\)), a central bank that chooses the nominal interest rate in an open-loop Nash game against the fiscal authority has no bounded equilibrium, whether fiscal policy is passive or active in Leeper's sense.

Between the two boundaries, \(1 < \rho < 1/\beta\), the private sector with \(i\) and \(\tau\) pegged is determinate, as in Leeper's active region, but under the assumptions of Proposition 4 the game with an interest-rate instrument still has no bounded equilibrium: this is the ring case above, so \(D = -1\). In Table 1 these are the draws with \(\rho = 1.004\) and \(1.008\). With \(\beta\) close to one the ring is narrow, so the two boundaries are close in value, but they answer different questions: whether the private sector is determinate when the instruments are pegged (\(\rho > 1\)), and whether the game has an equilibrium (\(\rho > 1/\beta\)).

\hypertarget{sec-macroprudential}{%
\subsection*{7.1 Central bank and macroprudential authority}\label{sec-macroprudential}}
\addcontentsline{toc}{subsection}{7.1 Central bank and macroprudential authority}

The same count applies when a macroprudential regulator takes the place of the fiscal authority. In the model with banks of \citet{BodensteinGuerrieriLaBriola2019}, at their calibration, the joint peg has one explosive root too few when the central bank's instrument is the interest rate (\(D_J + a_J = -1\)) and the right number when it is inflation, and the game inherits both counts: \(D = -1\) and \(D = 0\).

A small version of that model shows that bank capital plays the role of debt. The macroprudential instrument is a tax on banks that affects bank capital, whose growth factor with the instruments held fixed is \(\rho_n\) (Appendix B.4). The boundary is again \(1/\beta\): \(D = -1 + \mathbf{1}[\rho_n > 1/\beta]\) with an interest-rate instrument and \(D = \mathbf{1}[\rho_n > 1/\beta]\) with an inflation instrument (60 of 60 random draws). With an interest-rate instrument the formula holds for \(D\) but, unlike in Proposition 4, not always for the joint-peg gap \(D_J\): capital, spreads and output interact inside the joint peg, and in some draws the interest-rate peg itself is not indeterminate.

\hypertarget{sec-beyond}{%
\section*{8. Beyond β-self-adjoint economies}\label{sec-beyond}}
\addcontentsline{toc}{section}{8. Beyond β-self-adjoint economies}

Theorem 2 rules out indeterminacy in \(\beta\)-self-adjoint economies. Outside the class it can occur. The monetary--fiscal game of Section 7 shows this for the second departure listed in Remark 1, a lagged state with its own dynamics. Here we take the first, firms that discount the future at a rate other than \(\beta\), through cognitive discounting \citep{Gabaix2020}, which already changes the determinacy conditions of the private sector when households and firms discount differently \citep{IdaKaminoyama2025}. In the two-country economy of Section 6, let price setters discount at \(\beta m\) with \(m < 1\). To first order, with hats for log deviations from the steady state, the price-setting equation becomes \(\kappa_R \hat\pi_{H,t} = \beta m\, \kappa_R \hat\pi_{H,t+1} + (\epsilon - 1)\, \widehat{mc}_{1,t}\), where \(mc_1\) is real marginal cost in the home country. Only the coefficient on expected inflation changes:\footnote{So \(m\) takes the place of the firms' cognitive discounting \(M^f\) in the coefficient \(\beta M^f\) on expected inflation in the Phillips curve of \citet{Gabaix2020}.} the slope \((\epsilon - 1)/\kappa_R\) does not depend on \(m\), and households and policymakers discount at \(\beta\). Myopia in the Euler equation alone, with risk sharing unchanged, would not change the count, because with inflation instruments that equation drops out of the Nash system (Section 5). We keep the linear-quadratic game of Section 2, linearized around zero inflation, with the \(Q_k\) of the case \(m = 1\) (Appendix B.1).

With weak expenditure switching, nothing changes: at the calibrations of Appendix B.5 where \(D = 0\) under \(m = 1\), \(D = 0\) for every \(m\) we tried. With strong switching, myopic firms can turn non-existence into indeterminacy. Take \(\eta = 6\), \(\gamma = 0.4\), \(\sigma = 2\) and \(\kappa_R = 1000\), where neither game has a bounded equilibrium when \(m = 1\) (type (ii)), and lower \(m\) in steps of \(0.01\). With CPI instruments, \(D = -1\) down to \(m = 0.34\) and \(D = +1\) from \(0.33\) on, far more myopia than in the calibration of \citet[p.~2285]{Gabaix2020}, where the firms' discounting is \(M^f = 0.8\). With PPI instruments, \(D = +1\) already at \(m = 0.99\) and at every lower \(m\). In both cases the count jumps by two, because a complex pair of roots, which lies on the circle \(|z| = 1/\sqrt\beta\) when \(m = 1\), moves inside the unit circle. How much myopia is needed therefore depends strongly on the instrument, and it also depends on price stickiness: at \(\kappa_R = 100\) the CPI game keeps \(D = -1\), and the PPI game \(D = 0\), at every \(m\) we tried. Where the switch occurs, equilibrium selection, rather than existence, becomes the policy problem.

\hypertarget{sec-conclusion}{%
\section*{9. Conclusion}\label{sec-conclusion}}
\addcontentsline{toc}{section}{9. Conclusion}

Open-loop Nash equilibria of linear-quadratic policy games fail for two reasons when each policymaker's best-response problem is well posed, and the counting identity separates them. The first reason is in the private sector. If the economy with all instruments pegged is indeterminate, its indeterminacy enters the Nash system as missing stable roots; this is why interest-rate strategies fail, and why, when cross effects are not too strong, an interest-rate game against a fiscal authority needs debt that would grow faster than \(1/\beta\) with the instruments held fixed. The second reason is in the strategic interaction. It requires some path of the instruments, persistent or oscillating, along which a policymaker's marginal objective responds more to the other policymakers' instruments than to its own. In the symmetric two-country economy with complete markets that path alternates in sign every period, the condition is met when expenditure switching is strong, and the boundary has a closed form in the sticky-price limit. In \(\beta\)-self-adjoint economies both failures take the form of non-existence, never indeterminacy; myopic firms and government debt, which lie outside the class, give examples of indeterminacy. How often the second failure occurs depends on the calibration: in the two-country economy it is less common when prices are more flexible or labor supply is less elastic.

The counting identity applies beyond the cases studied here. In a game among a central bank, a fiscal authority and a macroprudential regulator that combines the two models of Section 7, for example, an interest-rate instrument leaves the Nash system two stable roots short when neither debt nor bank capital would grow faster than \(1/\beta\) and cross effects are weak (Appendix B.4). These results concern games in which policymakers commit to paths at date 0. We leave two questions open: whether the same instruments admit equilibria without commitment, and which features of larger models produce the indeterminacy that \citet{Coenen2008} report.

\hypertarget{sec-data}{%
\section*{Data availability}\label{sec-data}}
\addcontentsline{toc}{section}{Data availability}

The paper uses no data. The replication package, which contains the code for all figures, tables and numerical results, is available on Zenodo at \url{https://doi.org/10.5281/zenodo.25687720}.

\hypertarget{sec-funding}{%
\section*{Funding}\label{sec-funding}}
\addcontentsline{toc}{section}{Funding}

This work was supported by JSPS KAKENHI Grant Number JP24K04971 and by research funds from Osaka Gakuin University. The funders had no role in the research or in the decision to submit the article for publication.

\hypertarget{sec-ai-declaration}{%
\section*{Declaration of generative AI and AI-assisted technologies in the manuscript preparation process}\label{sec-ai-declaration}}
\addcontentsline{toc}{section}{Declaration of generative AI and AI-assisted technologies in the manuscript preparation process}

During the preparation of this work, the author used Claude (Anthropic) to develop derivations and proofs, to write and run the code for the numerical exercises and figures, to search the literature, and to draft and edit the text. The author directed the research, reviewed and edited the text, verified the proofs, computations and references, and takes full responsibility for the content of the published article.

\bibliographystyle{elsarticle-harv}
\bibliography{refs}

\hypertarget{sec-app-proofs}{%
\section*{Appendix A. Proofs}\label{sec-app-proofs}}
\addcontentsline{toc}{section}{Appendix A. Proofs}

\hypertarget{sec-app-lemma}{%
\subsection*{A.1 Proof of the structure of K}\label{sec-app-lemma}}
\addcontentsline{toc}{subsection}{A.1 Proof of the structure of K}

Write \(s = 1/(\beta z)\), and let \(\mu_k\) collect policymaker \(k\)'s multipliers on the private equations in a path \(w_t = z^t w\). Along such a path the multiplier terms of (3) add up to \((A_0' + \beta z A_-' + (\beta z)^{-1} A_+')\, \mu_k = A(s)' \mu_k\). The rows of (3) for \(x\) read \(Q_{k,x\cdot}(z)\, y + A_J(s)'\, \mu_k = 0\), so \(\mu_k = -A_J(s)'^{-1} Q_{k,x\cdot}(z)\, y\). The rows for \(u_k\) read \(Q_{k,u_k\cdot}(z)\, y + a_k(s)'\, \mu_k = 0\), where \(a_k\) collects the columns of \(A\) for \(u_k\). Substituting \(\mu_k\) and using that the \(x\)-block of \(T_k(s)\) is \(-A_J(s)^{-1} a_k(s)\), the \(u_k\) rows become \(T_k(s)'\, Q_k(z)\, y = 0\). Along the private equations \(y = T(z)\, u\), so the row block of \(K\) for policymaker \(k\) is \(T_k(s)'\, Q_k(z)\, T(z)\), which is (8). On \(|z| = 1/\sqrt\beta\) we have \(s = \bar z\). Since the coefficients are real, \(T_k(s)' = T_k(z)^{*}\), and by the Hessian property (Section 2) \(Q_k(z)^{*} = Q_k(s)' = Q_k(z)\), so \(K_{kk} = T_k(z)^{*} Q_k(z) T_k(z)\) is Hermitian. \(\square\)

\hypertarget{sec-app-selfadjoint}{%
\subsection*{A.2 Invariance in Theorem 2}\label{sec-app-selfadjoint}}
\addcontentsline{toc}{subsection}{A.2 Invariance in Theorem 2}

Recall \(T(z)\) and \(s = 1/(\beta z)\) from Lemma 1, and \(\Psi\), \(\Lambda\) and \(\hat A\) from Definition 1. Hats on matrices denote objects written in rates of change, in which the private sector looks the same at \(z\) and at \(s\). Let \(\hat T = \Psi^{-1} T\) and \(\hat Q_k(z) = \Psi(s)' Q_k(z) \Psi(z)\), and let \(\psi_j\) be the entry of \(\Psi\) for instrument \(u_j\), which is one if \(u_j\) is a rate variable. Then \(\hat A(z)\, \psi_j(z) \hat T_j(z) = \psi_j(z) \Lambda(z) A(z) T_j(z) = 0\), and the instrument rows of \(\psi_j \hat T_j\) are constant. The system \(\hat A\) is invariant under \(z \mapsto s\), and wherever \(A_J(z)\) is invertible it determines the other rows uniquely, so \(\psi_j \hat T_j\) is invariant.

\emph{Invariance of \(K\).} By Lemma 1, \(K_{kj}(z) = \hat T_k(s)' \hat Q_k(z) \hat T_j(z)\). The Hessian property \(Q_k(s)' = Q_k(z)\) (Section 2) gives \(\hat Q_k(s) = \Psi(z)' Q_k(s) \Psi(s) = \big(\Psi(s)' Q_k(z) \Psi(z)\big)' = \hat Q_k(z)'\), and condition (b) of Definition 1 gives \(\hat Q_k(z)' = \hat Q_k(z)\), so \(\hat Q_k(s) = \hat Q_k(z)\). With the invariance of \(\psi_k \hat T_k\), \(K_{kj}(s) = \hat T_k(z)' \hat Q_k(s) \hat T_j(s) = c_k(z)\, c_j(z)^{-1}\, \hat T_k(s)' \hat Q_k(z) \hat T_j(z) = c_k(z)\, c_j(z)^{-1} K_{kj}(z)\) with \(c_k(z) = \psi_k(s)/\psi_k(z)\). Hence \(K(s) = C K(z) C^{-1}\) with \(C = \operatorname{diag}(c_k)\), and \(C\) is a multiple of the identity when all instruments are rate variables or all are level variables, so that \(K(s) = K(z)\). In all cases \(\det K(s) = \det K(z)\). A rational function that is invariant under \(z \mapsto s\) depends on \(z\) only through \(h(z) = (1 - \beta z)(1 - z^{-1})\), which is real on \(|z| = 1/\sqrt\beta\). There \(\det K\) is therefore a real function of \(h\), and so is \(K\) itself when all instruments are of one kind.

\emph{Invariance of \(\det A_J\).} By condition (a), \(\det \hat A_J = \det \Lambda_J \det A_J \det \Psi_J\) is invariant under \(z \mapsto s\). Every entry of \(\Lambda\) and \(\Psi\) is an integer power of \(g(z) = 1/(1 - z^{-1}) = z/(z - 1)\), so \(\det \hat A_J = g^e \det A_J\) for an integer \(e\). Since \(g(s) = 1/(1 - \beta z)\),
\[
\frac{\det A_J(z)}{\det A_J(s)} = \left(\frac{g(s)}{g(z)}\right)^{e} = \left(\frac{z - 1}{z(1 - \beta z)}\right)^{e} .
\]
If \(e \neq 0\), the right side has a zero or a pole at \(z = 1\), so \(\det A_J\), which is finite at both points, would vanish at \(1\) or at \(1/\beta\). Assumption (R2) excludes both. Hence \(e = 0\) and \(\det A_J(s) = \det A_J(z)\). The rest of the proof is in the text. \(\square\)

\hypertarget{sec-app-models}{%
\section*{Appendix B. Models}\label{sec-app-models}}
\addcontentsline{toc}{section}{Appendix B. Models}

\hypertarget{sec-app-twocountry}{%
\subsection*{B.1 The two-country economy}\label{sec-app-twocountry}}
\addcontentsline{toc}{subsection}{B.1 The two-country economy}

Country 1 (home) produces good \(H\) and country 2 (foreign) produces good \(F\). Country 2's equations mirror country 1's. With \(q\) the real exchange rate and \(p_H\), \(p_F\) the producer prices, each in units of its own country's consumption basket,
\[
c_1 = \Big[(1-\gamma)^{1/\eta} c_{H,1}^{(\eta-1)/\eta} + \gamma^{1/\eta} c_{F,1}^{(\eta-1)/\eta}\Big]^{\eta/(\eta-1)},
\]
\[
c_{H,1} = (1-\gamma)\, p_H^{-\eta} c_1, \quad
c_{F,1} = \gamma\, (p_F q)^{-\eta} c_1 ,
\]
\[
\varpi_1 = c_1^{-\sigma}, \qquad \varpi_1 = \beta R_1 \varpi_{1,t+1} / \pi_{1,t+1}, \qquad w_1 = \chi n_1^{\varphi} / \varpi_1,
\]
\[
mc_1 = \tau_s w_1 / p_H ,
\]
\[
(1-\epsilon) + \epsilon\, mc_1 - \kappa_R (\pi_{H} - 1)\pi_{H} + \beta \kappa_R \frac{\varpi_{1,t+1}}{\varpi_1} \frac{p_{H,t+1}}{p_H} (\pi_{H,t+1} - 1)\pi_{H,t+1} \frac{y_{1,t+1}}{y_1} = 0 ,
\]
\[
p_H = p_{H,t-1}\, \pi_H / \pi_1, \qquad y_1 \big(1 - \tfrac{\kappa_R}{2}(\pi_H - 1)^2\big) = c_{H,1} + c_{H,2}, \qquad y_1 = n_1 ,
\]
and complete markets give \(\varpi_2 = q \varpi_1\). Here \(\varpi_1\) is the marginal utility of consumption, \(R_1\) the gross nominal interest rate, \(w_1\) the real wage, \(mc_1\) real marginal cost, and \(\pi_1\) and \(\pi_H\) are gross CPI and producer-price inflation in country 1. Firms pay a share \(\tau_s = (\epsilon - 1)/\epsilon\) of their wage bill; the rest is a subsidy financed by lump-sum taxes, which removes the steady-state markup. Policymaker \(k\) maximizes \(\sum_t \beta^t \big[c_k^{1-\sigma}/(1-\sigma) - \chi n_k^{1+\varphi}/(1+\varphi)\big]\) and uses \(\pi_k\) (CPI) or the producer-price inflation of its good (PPI) as its instrument. Unless stated otherwise, \(\beta = 0.99\), \(\epsilon = 11\), \(\varphi = 1\), \(\chi = 1\), \(\kappa_R = 100\). In Section 8, the coefficient \(\beta\) on expected inflation in the linearized price-setting equation, and in its adjoint in the first-order conditions, is replaced by \(\beta m\). The steady state (zero inflation) and the \(Q_k\) stay those of \(m = 1\). In the nonlinear game with \(m < 1\), zero inflation is no longer the Nash steady state; we abstract from this shift.

\textbf{Construction of the Nash system.} For each policymaker we form the Lagrangian of its nonlinear problem, with the private-sector equations of both countries as constraints, and take first-order conditions with respect to every variable except the other policymaker's instrument. A variable dated \(t+1\) in an equation dated \(t\) enters the condition for date \(t+1\) through the multiplier of date \(t\) divided by \(\beta\), and a variable dated \(t-1\) enters through the multiplier of date \(t+1\) multiplied by \(\beta\). At the steady state above the first-order conditions are linear in the multipliers, which gives their steady-state values. There are two more conditions than multipliers, one for each instrument, and at zero inflation all of them hold (the largest residual on the grid of Section 6 is \(2 \times 10^{-14}\)). The zero-inflation steady state is therefore a steady state of the Nash game, although the terms-of-trade motive remains in the multipliers. We then linearize the private-sector equations and the first-order conditions around the steady state, in levels, as Dynare does. Because the steady-state multipliers remove the first-order terms, the linearized conditions are those of the linear-quadratic game of Section 2, where, as described there, \(Q_k(z)\) is the matrix of second derivatives of policymaker \(k\)'s Lagrangian at the steady state: the curvature of the utility function plus the curvature of the constraints weighted by the steady-state multipliers, including the cross derivatives between adjacent dates in the forward-looking equations, which give the terms in \(z\) and \(z^{-1}\) (for example, the product of \(\varpi_{1,t}\) and \(\pi_{H,t+1}\) in the price-setting equation). Only derivatives of the utility function and of the constraints (written with the CES demand functions) enter, and they are continuous in \(\sigma\) and \(\eta\), so \(\sigma = 1\), the logarithmic case, needs no separate treatment. The Cobb--Douglas case \(\eta = 1\) is not on our grid.

\textbf{β-self-adjointness.} With inflation instruments, the nominal interest rate \(R_k\) enters only country \(k\)'s Euler equation and no objective. The first-order condition for \(R_k\) sets the multiplier on that Euler equation to zero, so the equation and \(R_k\) leave the Nash system; \(R_k\) is then read off the Euler equation. In the remaining linearized system, inflation rates are rate variables and consumption, hours, output, marginal cost and relative prices are level variables. Hats denote log deviations, as in Section 8; these only rescale the variables by constants (the hats on matrices in Appendix A.2 have a different meaning). The price-setting equation becomes \((\epsilon - 1)\, \widehat{mc}_1 - \kappa_R(1 - \beta z)\hat\pi_H = 0\) (the terms in \(\varpi_{t+1}/\varpi_t\), \(p_{H,t+1}/p_H\) and \(y_{t+1}/y_t\) multiply \(\pi_{H,t+1} - 1\) and vanish at first order), the relative price accumulates as \((1 - z^{-1})\hat p_H = \hat\pi_H - \hat\pi_1\), and the other equations are static. In the variables of \(\Psi\), where a level enters as its first difference times \(1/(1 - z^{-1})\), multiplying the price-setting equation by \(1 - z^{-1}\) gives \((\epsilon - 1)\, \Delta\widehat{mc}_1 - \kappa_R h(z)\hat\pi_H = 0\), so condition (a) of Definition 1 holds. Condition (b) involves \(Q_k(z)\), which contains the curvature of the forward-looking price-setting equation. Two cancellations make it hold. Because firms and policymakers discount at the same \(\beta\), the contributions of the price-setting equation at dates \(t\) and \(t-1\) to the first-order condition for \(\pi_H\) cancel, so the steady-state multiplier on the relative-price equation is zero; for the same reason the squared inflation terms of the price-setting equation cancel. What remains of its curvature is a product of \(\pi_H\) and the change in a level, which has a constant coefficient in the variables of \(\Psi\); the other second derivatives are products of two levels or squares of inflation. Numerically, at all 144 calibrations of Section 6 (CPI and PPI instruments) and four test points \(z\), the asymmetry of \(\Psi(1/(\beta z))'\, Q_k(z)\, \Psi(z)\) is below \(10^{-14}\) relative to its largest entry. We also check the conclusions of Theorem 2 at these calibrations: \(\max \lVert K(1/(\beta z)) - K(z)\rVert / \lVert K(z)\rVert \le 6 \times 10^{-15}\) at four test points, the finite nonzero roots of the Nash system are paired \(\lambda \leftrightarrow 1/(\beta\bar\lambda)\) to within \(5 \times 10^{-8}\), and the roots at \(0\) and at \(\infty\) are equal in number.

\textbf{The models of \citet{BodensteinGuerrieriLaBriola2019}.} We take the two models of their paper, a two-country economy and an economy with banks, from the authors' replication files, at their parameter values. From the private equations and the objectives in these files we form the open-loop Nash system, linearize it and count its roots, and we count the roots of the private sector with both instruments pegged. Dynare's check of the same linear systems for the main combinations gives the same counts and confirms the rank condition where \(D = 0\). In the two-country model, \(D\) and \(D_J + a_J\) are both \(0\) when both central banks set producer-price inflation, both \(-2\) when both set interest rates, and both \(-1\) when one sets the interest rate and the other producer-price inflation, CPI inflation or the change in the exchange rate.\footnote{When the other central bank sets output, one root has modulus one, outside Assumption (R3).} In the model with banks, where the regulator sets the tax on banks, both are \(0\) when the central bank sets inflation and \(-1\) when it sets the interest rate. As a check of the direction, we also formed the Nash system of a two-country model with Calvo pricing (probability 0.75 of not resetting the price, \(\sigma = 2\), \(\eta = 1.0001\), \(\gamma = 0.4\), complete markets, \(\beta = 0.99\)) with their toolbox and solved it with Dynare 6.0 (under GNU Octave). With interest-rate instruments Dynare reports that there is no stable equilibrium (\(D = -2\)), and with producer-price inflation instruments the equilibrium is unique.

\hypertarget{sec-app-boundary}{%
\subsection*{B.2 The boundaries in the sticky-price limit}\label{sec-app-boundary}}
\addcontentsline{toc}{subsection}{B.2 The boundaries in the sticky-price limit}

We derive (11) and its PPI counterpart by computer algebra (SymPy) in three steps; the derivation and the code for all numerical results are part of the replication package. First, we linearize the equilibrium conditions of Appendix B.1 around the symmetric steady state, form the open-loop Nash system and solve the first-order conditions for the multipliers' steady-state values. Second, we evaluate the lag polynomial of the Nash system at \(z = -1/\sqrt\beta\) and eliminate every variable other than the two instruments, using the constraints and all first-order conditions except each central bank's condition for its own instrument. This gives \(K(-1/\sqrt\beta)\) as a matrix of rational functions of \(\eta\), \(\gamma\), \(\sigma\), \(\varphi\) and \(\kappa_R\). Third, we expand the blocks \(K_{11} \pm K_{12}\) for large \(\kappa_R\) and keep the leading term. To keep \(\sqrt\beta\) rational, the computation sets \(\beta = 0.99^2\), with \(\epsilon = 11\). For CPI instruments, with \(\Omega = 1 + 4\gamma(1 - \gamma)(\eta\sigma - 1) > 0\) and
\[
F = \sigma + (1 + \varphi)(1 - 2\gamma) - \Omega,
\]
the leading terms are, up to positive constant factors,
\[
K_{11} + K_{12} \approx -\frac{\kappa_R^2}{\varphi + \sigma},
\qquad
K_{11} - K_{12} \approx -\kappa_R\,\frac{\Omega F}{\gamma\sigma(\varphi\Omega + \sigma)} .
\]
The sum block keeps its sign for all \(\eta\), and the difference block, which corresponds to instruments that move in opposite directions, changes sign once in \(\eta > 0\), where \(F = 0\); solving for \(\eta\) gives (11). For PPI instruments we state the result for \(\varphi = 1\), where, again up to positive constant factors,
\[
K_{11} + K_{12} \approx \kappa_R^2\,\frac{\Phi(\eta)}{(1 + \sigma)(\Omega + \sigma)^2},
\qquad
K_{11} - K_{12} \approx -\kappa_R^2\,\frac{(1 + \sigma - 2\gamma)\,\Omega}{(\Omega + \sigma)^2} .
\]
Here the difference block keeps its sign, and the sum block changes sign where
\[
\Phi(\eta) = 8\gamma^2(1 - \gamma)^2\sigma^3\eta^2 - 2\gamma(1 - \gamma)\sigma\big(2 + 3\sigma + \sigma^2 - 4\gamma + 4\gamma\sigma - 8\gamma^2\sigma\big)\eta + a_0 = 0,
\]
\[
a_0 = -(1 - 2\gamma)^3 - (1 - 2\gamma + 2\gamma^2)\sigma^2 - 2(1 - \gamma^2)(1 - 2\gamma)^2\sigma .
\]
For \(0 < \gamma < 1/2\), \(a_0 < 0\) and the coefficient of \(\eta^2\) is positive, so \(\Phi\) has exactly one positive root,
\[
\eta^*_{\mathrm{PPI}} = \frac{b + \sqrt{b^2 - 32\gamma^2(1 - \gamma)^2\sigma^3 a_0}}{16\gamma^2(1 - \gamma)^2\sigma^3},
\]
where
\[
b = 2\gamma(1 - \gamma)\sigma\big(2 + 3\sigma + \sigma^2 - 4\gamma + 4\gamma\sigma - 8\gamma^2\sigma\big).
\]
For general \(\varphi\), the coefficient of \(\eta^2\) in the sum block for PPI instruments has the sign of \(\sigma - \varphi(\varphi - 1)\), and numerically the PPI boundary disappears when \(\varphi(\varphi - 1)\) exceeds \(\sigma\). That the boundaries do not depend on \(\beta\) is supported numerically: for \(\varphi = 1\), those computed at \(\beta = 0.99\) and \(\kappa_R = 10^4\) match the formulas within 1\% at all 18 points of Appendix B.5, and those computed at \(\beta = 0.90\) and \(\kappa_R = 10^6\) match within 0.1\% at six of them.

These leading terms give the boundary of the period-two test. That the test decides \(D\) requires, in addition, that \(\det\mathcal K\) changes sign at most once on the circle and vanishes at neither end (Proposition 3), and that its sign at frequency zero does not change with \(\eta\); these properties are verified numerically on the grid of Section 6, where \(\varphi = 1\) (Table 2). For \(\varphi < 1\) the determinant can change sign more than once, and the whole interval must then be checked: at \(\varphi = 0.5\) and \(\kappa_R = 100\), comparing the two ends misses 12 of the failures on the grid of Section 6.

\hypertarget{sec-app-incomplete}{%
\subsection*{B.3 Incomplete markets}\label{sec-app-incomplete}}
\addcontentsline{toc}{subsection}{B.3 Incomplete markets}

We replace complete markets in the model of Appendix B.1 with financial autarky, or with a single traded bond made stationary by a debt-elastic premium (elasticity 0.01), on a grid of 27 calibrations: \(\sigma \in \{1, 2, 5\}\), \(\eta \in \{0.5, 1.5, 4\}\), \(\gamma \in \{0.05, 0.15, 0.4\}\), \(\kappa_R = 100\), for CPI and PPI instruments. No game that the count classifies is indeterminate. In the bond economy Theorem 2 does not apply (Section 6); under autarky we have not checked the structure of Definition 1. The failures at high trade elasticities under complete markets (for example, CPI strategies with \(\sigma = 2\), \(\gamma = 0.3\) and \(\eta = 3\)) do not occur on this grid, nor for \(\eta\) from 4 to 30 at \(\kappa_R = 100\) and \(1000\). Failures occur instead at low elasticities. On a finer scan with \(\sigma = 2\) and \(\eta\) from 0.3 up, they occur for \(\eta\) below roughly 0.5 to 0.7, depending on openness, except for PPI strategies under autarky, where at low openness they occur only in an interval around 0.5. In the case we inspected in detail (autarky, CPI strategies, \(\sigma = 2\), \(\gamma = 0.15\)), roots of the Nash system lie on the circle \(|z| = 1/\sqrt\beta\). On the grid the failures appear only at \(\eta = 0.5\), in each market structure for CPI strategies in 9 of 27 calibrations and for PPI strategies in 6 of 27. Three of the calibrations in each of these four sets have \(\eta\sigma = 1\) and roots on the unit circle, outside Assumption (R3), so there the count does not classify the game. We have not identified the mechanism behind these changes.

\hypertarget{sec-app-mf}{%
\subsection*{B.4 The monetary--fiscal and macroprudential games}\label{sec-app-mf}}
\addcontentsline{toc}{subsection}{B.4 The monetary--fiscal and macroprudential games}

The monetary--fiscal game is the linear model of Section 7. With \(\beta = 0.99\), Table 1 draws, independently for each instrument of the central bank, 60 games with \(\vartheta, \delta \sim U(0, 1)\), \(\sigma \sim U(0.5, 4)\), \(\kappa \sim U(0.01, 0.5)\), \(\nu \sim U(0, 0.5)\) and diagonal objectives: the central bank's weights on \(x\) and \(\pi\), and the fiscal authority's weights on \(x\), \(\tau\) and \(b\), are drawn from \(U(0.05, 2)\), and the fiscal objective also contains \(\pi\), with a weight from the same distribution, with probability one half. Here \(U(a, b)\) denotes the uniform distribution between \(a\) and \(b\). A further 40 games for each instrument draw the same parameters with random objectives \(Q_k = X_k X_k'\), where \(X_k\) is a \(5 \times 5\) matrix of independent standard normal entries; with the 120 draws of Table 1 they make up the 200 monetary--fiscal games of Appendix B.5. Each set of draws uses NumPy's default generator with seed 0. The macroprudential game has the IS curve \(x_t = x_{t+1} - \sigma^{-1}(i_t + \varsigma_t - \pi_{t+1})\) with the spread \(\varsigma_t = -\psi(n_t - x_t)\), the Phillips curve \(\pi_t = \beta\pi_{t+1} + \kappa x_t\), and bank capital \(n_t = \rho_n n_{t-1} + \zeta x_t - \tau^b_t\), where \(\tau^b_t\) is the tax on banks. The central bank minimizes \(\tfrac12(\pi^2 + \lambda_x x^2)\); the regulator minimizes \(\tfrac12(\varsigma^2 + \lambda_m x^2)\) and uses \(\tau^b_t\). For each instrument we compute it at \(\rho_n \in \{0.5, 0.9, 0.98, 1.005, 1.03\}\) with \(\sigma = 1\), \(\kappa = 0.1\), \(\psi = 0.5\), \(\zeta = 0.3\), \(\lambda_x = 0.25\) and \(\lambda_m = 0.5\), and at 30 random draws with \(\rho_n\) from the same set, \(\sigma \sim U(0.5, 4)\), \(\kappa \sim U(0.01, 0.5)\), \(\psi \sim U(0.1, 2)\), \(\zeta \sim U(0, 1)\) and the four weights of the two objectives from \(U(0.05, 2)\).

The three-player game of Section 9 adds the bank block and the regulator to the monetary--fiscal game, with \(\rho_n = 0.9\) and parameters drawn from ranges in which cross effects are weak: \(\vartheta, \delta \sim U(0, 1)\), \(\sigma \sim U(0.5, 4)\), \(\kappa, \psi \sim U(0.1, 0.5)\), \(\nu \sim U(0, 0.1)\), \(\zeta \sim U(0, 0.3)\), and weights from \(U(0.05, 2)\). With an interest-rate instrument, \(D = -2\) in 40 of 40 draws at \(\rho = 0.99\) and \(D = 0\) in 40 of 40 at \(\rho = 1.03\); with an inflation instrument, \(D = 0\) in 40 of 40 and \(D = +2\) in 39 of 40.

\hypertarget{sec-app-checks}{%
\subsection*{B.5 Numerical exercises}\label{sec-app-checks}}
\addcontentsline{toc}{subsection}{B.5 Numerical exercises}

Table 2 lists the main numerical exercises behind the paper; further scans are described where they are used. In every parameterization we count the stable roots of the Nash system against the dimension \(d\) of Section 2.

The code for all numerical exercises and figures was written and run with Claude Opus 5.5 and 5.6 (Anthropic), which were also used in developing the proofs. The replication package contains the code and compares the numbers stated in the paper with the computed ones.

\begin{longtable}[]{@{}
  >{\raggedright\arraybackslash}p{(\columnwidth - 6\tabcolsep) * \real{0.3506}}
  >{\raggedright\arraybackslash}p{(\columnwidth - 6\tabcolsep) * \real{0.1039}}
  >{\raggedright\arraybackslash}p{(\columnwidth - 6\tabcolsep) * \real{0.0779}}
  >{\raggedright\arraybackslash}p{(\columnwidth - 6\tabcolsep) * \real{0.4675}}@{}}
\caption{\emph{Table 2.} Numerical exercises. Size is the number of parameterizations.}\tabularnewline
\toprule\noalign{}
\begin{minipage}[b]{\linewidth}\raggedright
Exercise
\end{minipage} & \begin{minipage}[b]{\linewidth}\raggedright
Section
\end{minipage} & \begin{minipage}[b]{\linewidth}\raggedright
Size
\end{minipage} & \begin{minipage}[b]{\linewidth}\raggedright
Checked
\end{minipage} \\
\midrule\noalign{}
\endfirsthead
\toprule\noalign{}
\begin{minipage}[b]{\linewidth}\raggedright
Exercise
\end{minipage} & \begin{minipage}[b]{\linewidth}\raggedright
Section
\end{minipage} & \begin{minipage}[b]{\linewidth}\raggedright
Size
\end{minipage} & \begin{minipage}[b]{\linewidth}\raggedright
Checked
\end{minipage} \\
\midrule\noalign{}
\endhead
\bottomrule\noalign{}
\endlastfoot
Rank condition & 2 & 618 & Full rank \\
Published models & 4 & 2 & \(D\) and \(D_J + a_J\) \\
Two-country grid & 6 & 144 & Condition (b), Theorem 2; test gives \(D\) \\
Sticky-price limit & 6 & 18 & Within 1\% of the limit \\
Incomplete markets & 6 & 108 & No indeterminacy (96 classified) \\
Monetary--fiscal & 7 & 120 & Proposition 4 when \(W_\times = 0\) \\
Macroprudential & 7.1 & 70 & Formula for \(D\) \\
Three-player game & 9 & 160 & \(D\) twice the monetary--fiscal gap (159) \\
Cognitive discounting & 8 & 16 & \(D\) as \(m\) varies \\
\end{longtable}

\emph{Rank condition.} At the 144 two-country calibrations, 200 monetary--fiscal games, 70 macroprudential games, 108 incomplete-market games and 96 games with cognitive discounting (16 calibrations and six values of \(m\)), the smallest relevant singular value of the map from the stable subspace to the predetermined components is at least \(9 \times 10^{-5}\) times the largest.

\emph{Proved identities.} The replication code also evaluates both sides of (5) and (6) in two-country, monetary--fiscal and macroprudential games and in randomly drawn linear-quadratic games. Since both identities are proved, this checks the code, not the results.

\emph{Published models.} The two models of \citet{BodensteinGuerrieriLaBriola2019}, with the instrument combinations listed in Appendix B.1.

\emph{Two-country grid.} At all 144 calibrations (72 for each instrument), \(D_J = a_J = 0\), best-response problems are well posed, and the conclusions of Theorem 2 hold (Appendix B.1). \(\det\mathcal K\) changes sign at most once on the circle \(|z| = 1/\sqrt\beta\) and vanishes at neither end, its sign at frequency zero does not change with \(\eta\), \(f = 2\ell\) and \(r = 0\), and the period-two test agrees with \(D\).

\emph{Sticky-price limit.} At 9 points for each instrument (\(\sigma \in \{1, 2, 4\}\), \(\gamma \in \{0.15, 0.3, 0.45\}\)), 18 in all, the numerical boundaries at \(\kappa_R = 10^4\) lie within 1\% of the limit; the boundaries at \(\kappa_R = 100\) are those of Figure 2.

\emph{Incomplete markets.} 27 calibrations, for autarky and the bond economy and for both instruments (Appendix B.3).

\emph{Monetary--fiscal and macroprudential games.} The 120 draws of Table 1 (Appendix B.4) satisfy \(\sum_k D_k^{BR} = -a_J\). The macroprudential game has, for each instrument, 5 fixed values of \(\rho_n\) and 30 random draws; the formula for \(D\) holds in all 60 random draws.

\emph{Cognitive discounting.} Six values of \(m\) from 1 to 0.1 in 16 calibrations: for each instrument and \(\kappa_R \in \{100, 1000\}\), \((\eta, \gamma) \in \{(0.5, 0.15), (2, 0.15), (2, 0.4), (6, 0.4)\}\) with \(\sigma = 2\). For the example of Section 8, \(m\) also runs from 1 to 0.01 in steps of 0.01. If \(\beta m\) also replaces \(\beta\) in the curvature terms of \(Q_k\), the CPI game at \(\kappa_R = 1000\) switches to \(D = +1\) at \(m = 0.47\) instead of \(0.33\) and at \(\kappa_R = 100\) to \(D = 0\) at \(m = 0.41\); the PPI game at \(\kappa_R = 1000\) still has \(D = +1\) from \(m = 0.99\) but \(D = 0\) from \(m = 0.30\) on.

\end{document}